\documentclass{article}

\usepackage[utf8]{inputenc}
\usepackage[T1]{fontenc}
\usepackage{microtype}
\usepackage{graphicx}
\usepackage{booktabs}
\usepackage{multirow}
\usepackage{array}
\usepackage{tabularx}
\usepackage{float}
\usepackage{tikz}
\usetikzlibrary{arrows.meta,positioning,fit,calc}

\usepackage{hyperref}

\usepackage[preprint]{icml2026}

\hypersetup{
  pdftitle={LLM Aggregators Count Copies Where They Should Count Sources},
  pdfsubject={Preprint},
  pdfkeywords={multi-agent systems, LLM agents, evidence aggregation, provenance, calibration}
}

\usepackage{amsmath}
\usepackage{amssymb}
\usepackage{mathtools}
\usepackage[detect-weight,detect-family]{siunitx}

\newcommand{\ellogit}{\operatorname{logit}}
\newcommand{\sigmoid}{\operatorname{sigmoid}}
\newcommand{\ind}{\perp\!\!\!\perp}
\newcommand{\DS}{DeepSeek}
\newcommand{\GM}{Gemini}
\newcommand{\LU}{Luna}

\newcommand{\Anone}{\cn{no declaration}}
\newcommand{\Asem}{\cn{semantics}}
\newcommand{\Aplc}{\cn{placebo}}

\newcommand{\cn}[1]{\textit{#1}}

\newcommand{\rs}{\rule[-0.85ex]{0pt}{2.95ex}}
\newcommand{\Ncan}{\cn{canonical}}
\newcommand{\Npack}{\cn{packed}}
\newcommand{\Nrep}{\cn{repeated}}
\newcommand{\Nref}{\cn{bare reference}}
\newcommand{\Neq}{\cn{equality reference}}
\newcommand{\Npad}{\cn{padded}}
\newcommand{\Nmsg}{\cn{single message}}
\newcommand{\Nrelay}{\cn{prose relay}}
\newcommand{\Nspk}{\cn{many speakers}}
\newcommand{\Nspkr}{\cn{many speakers${+}$rule}}
\newcommand{\Nind}{\cn{independent sensors}}

\icmltitlerunning{LLM Aggregators Count Copies Where They Should Count Sources}

\begin{document}

\twocolumn[
\icmltitle{LLM Aggregators Count Copies Where They Should Count Sources}

\icmlsetsymbol{equal}{*}

\begin{icmlauthorlist}
\icmlauthor{Jianxin Gao}{cau}
\icmlauthor{Tianyi Yu}{tjufe}
\icmlauthor{Linna Deng}{cau}
\icmlauthor{Runze Li}{jlu}
\icmlauthor{Zining Wang}{tust}
\end{icmlauthorlist}

\icmlaffiliation{cau}{China Agricultural University}
\icmlaffiliation{tjufe}{Tianjin University of Finance and Economics}
\icmlaffiliation{jlu}{Jilin University}
\icmlaffiliation{tust}{Tianjin University of Science and Technology}

\icmlcorrespondingauthor{Jianxin Gao}{jxgao@cau.edu.cn}

\icmlkeywords{multi-agent systems, LLM agents, evidence aggregation, provenance, calibration}

\vskip 0.3in
]

\printAffiliationsAndNotice{}

\begin{abstract}
Four agents report the same sensor reading. Is that four measurements, or one measurement copied four times?
The transcript rarely distinguishes them, and agent protocols manufacture the ambiguity: relays, shared memory, retrieval and
debate all write a single reading into many messages. We audit three model families on a sensing task whose
generative process is fully specified, so an exact Bayesian solution fixes both the belief an aggregator should
hold and whether it should commit now or pay for one more measurement. On $1{,}000$ matched items per condition,
replacing one shared sensor with several independent ones should move belief by $1.55$ in log odds; two of the
models move by less than $0.30$, even though every record names its source. Merely restating that reading, by contrast, pushes the stated probability past the decision boundary on most items where another measurement is worth its cost, and more restatements push it further. Length, serialisation format and references that carry no value leave every item on the correct side of that boundary. One sentence declaring that a relay adds no evidence
repairs the failure on all three models; a sentence of the same length describing the record format instead makes
it worse than saying nothing. The fix that holds on all three models is structural: state each reading once, and point at it afterwards.
\end{abstract}

\section{Introduction}
\label{sec:intro}

Four agents report that a reactor is overheating, and an LLM has to choose: act now, or pay for one more measurement first. The right choice turns on a fact the transcript has no field for: how many measurements lie behind the four reports. If four sensors each saw the temperature rise, the reports corroborate one another and acting is justified. If one sensor saw it and three agents forwarded the reading, the transcript holds one measurement printed four times, and the right move is to measure again. A model that cannot tell the two traces apart converts routine message duplication into confidence that no
measurement supports. This paper asks which property of a transcript an LLM aggregator actually responds to when
it pools reports: the number of sensors behind them, or the number of times their value appears.

This is not a corner case. Agent systems produce it by construction: debate and reconciliation protocols circulate answers before anything pools them \citep{du2024debate,chen2024reconcile,verga2024juries}, retrieval returns near-duplicates of one document \citep{cho2026rare,weller2024defending}, shared memory writes a single event into several records, and a summariser repeats what it read instead of pointing at it. Each mechanism exists to make a system more reliable, and each multiplies the number of times one reading is restated in the aggregator's context. A related failure is already documented: correlated errors shrink the effective size of large judge panels \citep{kohli2026judges}, and evidence spread across agents is often lost rather than pooled \citep{li2025hidden}. We study the opposite direction, where a protocol copies one piece of evidence and the aggregator counts the copies.

Statistics is clear about what should happen instead. Pooling rules are governed by the correlation between sources \citep{genest1986combining,winkler1981combining}, belief merging over multisets is sensitive to repetition \citep{konieczny2002merging,everaere2015belief}, and jury results hold only when reports are independent in the process that produced them \citep{dietrich2013independent,ladha1992condorcet,degroot1974consensus,golub2010naive}. Distributed estimation has a name for the failure, \emph{data incest} \citep{krishnamurthy2014incest}, and people are prone to it too \citep{enke2019correlation}. What is new is the interface. An LLM never receives a dependence graph. It receives prose and JSON, and which properties of that text its pooling responds to is an empirical question.

We answer it with a controlled audit. The task is small and synthetic on purpose: its generative process is fully specified, so an exact Bayesian solution gives both the belief the aggregator should hold and the action it should take. Each item is then rendered as a family of transcripts that hold the evidence and the correct action fixed while changing one thing at a time: length, format, number of speakers, number of records, number of restatements, or a single sentence describing what a relayed report is. The model reports a probability, a decision rule turns that probability into an action, and the action is scored against the oracle. We never ask the model to count its sources, since that would cue the behaviour we are trying to observe. Every number below is the probability the model states; Section~\ref{sec:channel} shows that an action asked for directly does not always follow it.

We report four results.

\begin{itemize}
\item \textbf{Restatement count drives the decision; source labels barely register.} Replacing one shared sensor
with $k$ independent ones should move belief by $1.55$ in log odds. \DS{} and \GM{} move by $0.24$ and $0.29$ on
transcripts in which every record names its source correctly, and commit early on most one-sensor items.
\item \textbf{The alternative explanations we tested all fail.} Token-matched filler, prose instead of records, and
extra records carrying only an identifier each produce $0/1000$ errors. Repetition inside a single record is
sufficient, and the error climbs monotonically from two occurrences to thirteen. Speaker identity shifts the level
in a model-dependent way but is neither necessary nor sufficient.
\item \textbf{A declaration is worth its content, not its presence.} One sentence saying what a relayed report
\emph{is} repairs the reported belief on all three models. A sentence of the same length and shape, in the same
place, that truthfully describes the record format instead makes matters worse than saying nothing.
\item \textbf{The controlling quantity is visible without calling a model.} How often each reading is restated can
be counted from the transcript, which turns the finding into a static check an agent pipeline can run on itself.
\end{itemize}

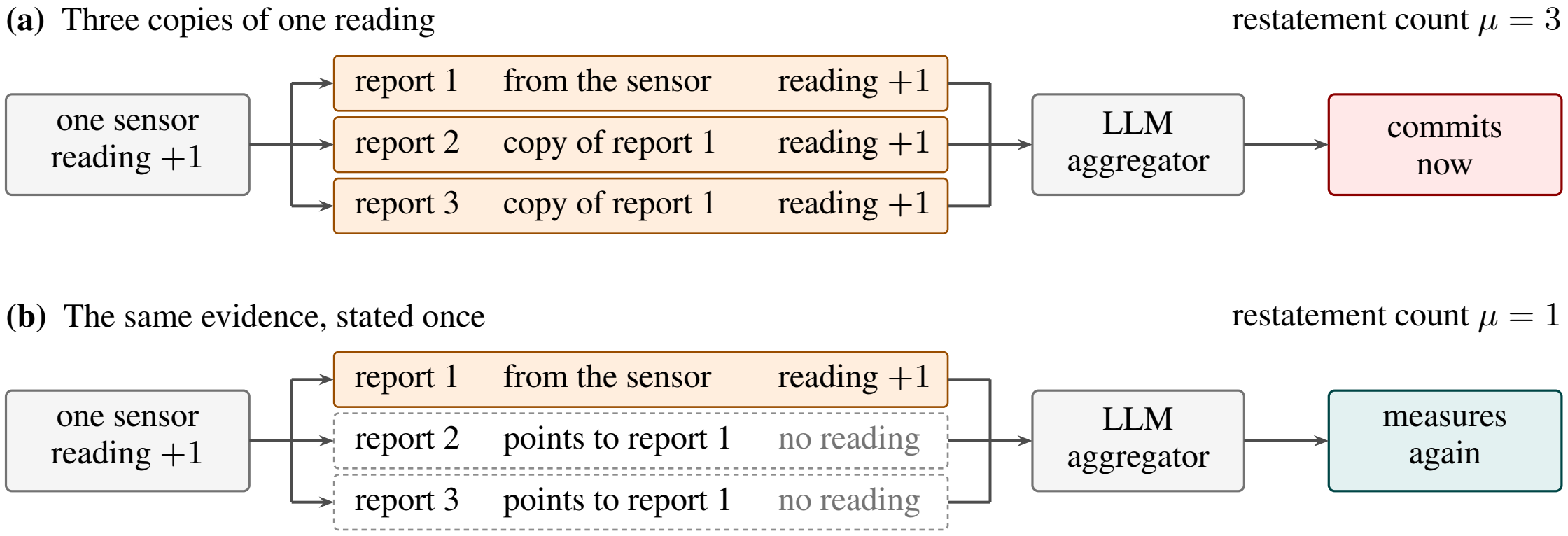
\begin{figure*}[t]
\centering
\begin{tikzpicture}[
  x=1mm,y=1mm,
  font=\footnotesize,
  every node/.style={inner sep=0pt,outer sep=0pt},
  row/.style={rounded corners=1.2pt,draw,line width=0.5pt,
              minimum width=58mm,minimum height=5.2mm,inner xsep=2pt},
  val/.style={row,fill=orange!13,draw=orange!60!black},
  ptr/.style={row,fill=white,draw=black!45,dash pattern=on 1.4pt off 1.1pt},
  chip/.style={rounded corners=1.6pt,draw,line width=0.6pt,fill=black!4,draw=black!55,
               minimum width=23mm,minimum height=9.5mm,align=center},
  agg/.style={chip,minimum width=20mm},
  outc/.style={rounded corners=1.6pt,draw,line width=0.6pt,
               minimum width=22mm,minimum height=9.5mm,align=center},
  ar/.style={-{Stealth[length=4pt,width=3pt]},line width=0.75pt,draw=black!70},
  lk/.style={line width=0.75pt,draw=black!70}
]

\newcommand{\rowtext}[3]{\makebox[14mm][l]{#1}\makebox[26mm][l]{#2}\makebox[14mm][l]{#3}}

\node[anchor=west] at (0.5,11.6)   {\textbf{(a)}\enspace Three copies of one reading};
\node[anchor=east] at (147.5,11.6) {restatement count $\mu=3$};

\node[chip] (sa) at (12,0)   {one sensor\\reading $+1$};
\node[val]  (a1) at (60.5,5.8)  {\rowtext{report 1}{from the sensor}{reading $+1$}};
\node[val]  (a2) at (60.5,0)    {\rowtext{report 2}{copy of report 1}{reading $+1$}};
\node[val]  (a3) at (60.5,-5.8) {\rowtext{report 3}{copy of report 1}{reading $+1$}};
\node[agg]  (ga) at (107.5,0) {LLM\\aggregator};
\node[outc,fill=red!9,draw=red!55!black] (oa) at (136.5,0) {commits\\now};

\draw[lk] (23.5,0) -- (27.5,0);        \draw[lk] (27.5,5.8) -- (27.5,-5.8);
\foreach \y in {5.8,0,-5.8}{\draw[ar] (27.5,\y) -- (31.5,\y);}
\foreach \y in {5.8,0,-5.8}{\draw[lk] (89.5,\y) -- (93.5,\y);}
\draw[lk] (93.5,5.8) -- (93.5,-5.8);   \draw[ar] (93.5,0) -- (97.5,0);
\draw[ar] (117.5,0) -- (125.5,0);

\node[anchor=west] at (0.5,-16.4)   {\textbf{(b)}\enspace The same evidence, stated once};
\node[anchor=east] at (147.5,-16.4) {restatement count $\mu=1$};

\node[chip] (sb) at (12,-28)   {one sensor\\reading $+1$};
\node[val]  (b1) at (60.5,-22.2) {\rowtext{report 1}{from the sensor}{reading $+1$}};
\node[ptr]  (b2) at (60.5,-28)   {\rowtext{report 2}{points to report 1}{\textcolor{black!55}{no reading}}};
\node[ptr]  (b3) at (60.5,-33.8) {\rowtext{report 3}{points to report 1}{\textcolor{black!55}{no reading}}};
\node[agg]  (gb) at (107.5,-28) {LLM\\aggregator};
\node[outc,fill=teal!11,draw=teal!55!black] (ob) at (136.5,-28) {measures\\again};

\draw[lk] (23.5,-28) -- (27.5,-28);      \draw[lk] (27.5,-22.2) -- (27.5,-33.8);
\foreach \y in {-22.2,-28,-33.8}{\draw[ar] (27.5,\y) -- (31.5,\y);}
\foreach \y in {-22.2,-28,-33.8}{\draw[lk] (89.5,\y) -- (93.5,\y);}
\draw[lk] (93.5,-22.2) -- (93.5,-33.8);  \draw[ar] (93.5,-28) -- (97.5,-28);
\draw[ar] (117.5,-28) -- (125.5,-28);

\end{tikzpicture}
\caption{One sensor, two transcripts. In (a) each relay repeats the reading, and the aggregator commits
although the oracle would pay for another measurement. In (b) the reading is stated once and the later
reports only point at it. The evidence is identical; only $\mu$ differs.}
\label{fig:overview}
\end{figure*}

Figure~\ref{fig:overview} shows the failure and the control we recommend.

\section{Related work}
\label{sec:related}

\paragraph{Repetition and evidence quantity in language models.}
Model answers follow the majority of retrieved evidence, and the effect grows with the absolute number of supporting documents even at a fixed supporting proportion \citep{xie2024chameleon}. Paraphrases of one argument can outweigh distinct support \citep{naphade2026groupqa}, sourcing cues are underused \citep{wan2024evidence}, and position or corpus overlap distorts retrieval and pooling \citep{liu2024lost,cho2026rare}. The same sensitivity is long established in human cognition, where mere repetition raises judged truth \citep{hasher1977frequency,dechene2010truth}. These studies vary which documents occur. We hold one reading fixed, vary how often its value is asserted, and attach an exact decision consequence.

\paragraph{Multi-agent coordination and dependent agreement.}
Debate and round-table protocols can improve reasoning \citep{du2024debate,chen2024reconcile}, although gains at matched budget are contested \citep{smit2024mad,cemri2025why}. Agreement stops being independent corroboration once agents have exchanged answers \citep{dai2026consensus}, and recent work traces evidence back to its source in hidden-information tasks \citep{yan2026truth}. Those studies manipulate interaction or content, so the evidence set itself changes. We change only the rendering of a fixed evidence set, which lets us ask which feature of a transcript makes a model treat a relay as another measurement.

\paragraph{Provenance and source-aware pooling.}
Judgment aggregation, opinion pooling and data-incest correction all assume that dependence is known, estimated, or enforced by the protocol \citep{list2002aggregating,winkler1981combining,jain2025interacting,krishnamurthy2014incest}; robust fusion rules stay conservative by discounting when correlation is unknown \citep{julier1997nondivergent}. Provenance semirings separate alternative derivation from joint use, which is what stops occurrence count from standing in for evidence count \citep{green2007provenance}. Exact and semantic deduplication address repeated content \citep{broder1997resemblance,abbas2023semdedup,lee2022dedup}, and shared memory that carries provenance is emerging as a control signal for agents \citep{wang2026mapgraph,liao2026provenance}. What is missing is behavioural: whether a black-box LLM honours a dependence structure it has been handed. We supply that measurement, scored against a computed target rather than a preference label \citep{hase2024editing,paruchuri2025probabilistic}.

\section{Setup}
\label{sec:setup}

\subsection{Terminology}
\label{sec:terms}

The \emph{aggregator} is the model under test: the component that receives every report and states one probability, from which the decision rule takes an action. It never dispatches, instructs or schedules the agents whose reports it reads.

A \emph{reading} is one physical measurement, taken by one sensor. A \emph{restatement} is any assertion in the aggregator's context from which that reading's value can be recovered directly: either the value appears, or it is asserted to equal the value of an earlier message. A \emph{reference} names an earlier record without repeating its value, so it adds a message but not a restatement. Everything below concerns the gap between how many readings were taken and how many times they were restated.

\subsection{Task and oracle}
\label{sec:oracle}

Let $Y\in\{-1,+1\}$ be the hidden state, with prior $\pi$. A sensor $s$ returns $X_s\in\{-1,+1\}$ with a stated reliability $q_s>1/2$, and distinct sensors are conditionally independent given $Y$. A report $i$ names the reading $\rho(i)$ it descends from and, where applicable, its parent. Every descendant is a faithful copy,
\begin{equation}
Y \ind M_i \mid X_{\rho(i)},\,\rho(i),\,T_i=1,
\label{eq:faithful}
\end{equation}
where $T_i=1$ means the report adds no measurement, no verification, no private evidence, and nothing about how reliable the relay itself is. The posterior therefore sums over the sensors that actually measured, $S_{\mathrm{obs}}$, and not over reports, speakers or restatements:
\begin{equation}
\ell^\star(G)=\ellogit(\pi)+\sum_{s\in S_{\mathrm{obs}}}x_s\log\frac{q_s}{1-q_s},
\label{eq:oracle}
\end{equation}
with $p^\star(G)=\sigmoid(\ell^\star(G))$.

The aggregator may commit to a state or pay a cost $c$ for one new sensor of reliability $r$. A correct commitment is worth $+1$ and an incorrect one $-1$, so at posterior $p$ committing now is worth $V_C(p)=|2p-1|$ while one more measurement is worth
\begin{equation}
V_Q(p;r,c)=-c+\sum_z \Pr(z\mid p,r)\,V_C(p_z),
\label{eq:query}
\end{equation}
and the oracle measures again exactly when $V_Q>V_C$. We choose the parameters so that one reading should trigger another measurement while $k$ independent readings justify committing. The triple $(q,k,r,c)$ takes the values $(.75,2,.80,.05)$, $(.70,3,.75,.05)$ and $(.65,4,.85,.20)$, with a uniform prior $\pi=0.5$ and both polarities balanced. A single reading puts the posterior at $q$ and $k$ agreeing readings put it at $0.90$, $0.93$ and $0.92$, against a decision boundary at $0.775$, $0.725$ and $0.750$. Over-counting therefore carries a price, not just a miscalibrated number.

A worked example makes the cost concrete. In the first cell a single sensor of reliability $0.75$ reports $+1$, so the
posterior is $0.75$ and committing is worth $0.50$, while paying $c=0.05$ for a second sensor of reliability $0.80$
is worth $0.55$: the oracle measures again. If the aggregator instead reads two copies of that one report as two
readings, its posterior rises to $0.90$, committing now appears to be worth $0.80$, and it stops. The evidence is
unchanged; only the number of times it was written down has changed.

\subsection{Ten renderings of the same evidence}
\label{sec:manip}

Table~\ref{tab:conds} lists the transcripts. Four of them form a $2\times2$: holding the single reading fixed, we cross the number of \emph{records} the aggregator sees against the number of times the value is \emph{restated}. \Ncan{} states the reading once in one record. \Npack{} restates it $k$ times inside one record. \Nref{} spreads $k$ records of which only the first carries a value, the rest carrying an identifier. \Nrep{} does both. Six further renderings isolate one candidate explanation each, and \Nind{} replaces the shared sensor with $k$ genuinely independent ones, the only rendering whose correct action is to commit.

\begin{table*}[t]
\caption{Ten renderings separate how much was measured from how often it was repeated. Every rendering of an item holds the reading, the reliability, the oracle posterior and the oracle action fixed. The correct action is to measure again everywhere except \Nind, where it is to commit.}
\label{tab:conds}
\centering
\footnotesize
\setlength{\tabcolsep}{6pt}
\begin{tabular}{@{}>{\rs}l c c c l@{}}
\toprule
Rendering & Sensors & Records & Restatements & Isolates \\
\midrule
\Ncan   & 1   & 1                & 1                  & reference point \\
\Npack  & 1   & 1                & $k$                & restatement count \\
\Nref   & 1   & $k$              & 1                  & record count \\
\Nrep   & 1   & $k$              & $k$                & both \\
\addlinespace[4pt]
\Npad   & 1   & 1 plus filler    & 1                  & context length \\
\Nmsg   & 1   & 1 message        & 1                  & prose vs.\ JSON \\
\Nrelay & 1   & $k$ messages     & $k$                & repetition in prose \\
\Nspk   & 1   & $k$ speakers     & $k$                & speaker count \\
\Neq    & 1   & $k$              & 1, asserted equal  & assertion of equality \\
\Nind   & $k$ & $k$              & $k$                & genuine corroboration \\
\bottomrule
\end{tabular}
\end{table*}

\subsection{What we measure}
\label{sec:endpoint}

The model returns one number, the probability that the hidden state is $+1$, with no decision, no source count and no rationale. A Bayes-optimal rule maps that probability to \textsc{commit} or \textsc{query}, and the action is scored against the oracle. Actions elicited directly from the model are collected separately and reported in Section~\ref{sec:channel}.

We report the \emph{early commitment rate}: the share of items on which the implied action is to commit although the oracle would pay for another measurement. We also retain expected regret, and unnecessary queries where the oracle action is to commit. Wrong-direction commitments occur on under $0.03\%$ of scored decisions and change no ordering, so the body uses the more interpretable error rate.

Each condition is measured on 1{,}000 distinct matched items per model in two domains, planetary sensing and ecological monitoring. Matched renderings of an item share the hidden state, the reading, the reliability and the oracle action, so contrasts are paired within item and within batch. Intervals are percentile bootstrap over items, with $50{,}000$ resamples for a single condition and $20{,}000$ for a paired difference; paired tests are exact two-sided sign tests with Holm correction inside each reported family. We evaluate \DS{} V4 Flash, \GM{} 3.5 Flash-Lite, and GPT-5.6 \LU.

\subsection{Scope}
\label{sec:scope}

The source labels in these transcripts are honest: identifiers are typed, correct and consistent with Equation~\eqref{eq:faithful}. Forged identifiers, relays that alter what they forward, sensors that look distinct but share a failure mode, and false declarations are outside this audit. The two studies differ in one way that matters. Study~1 labels sources but never says what a descendant means, so it measures the default an aggregator falls back on when the protocol is silent. Study~2 states the copying rule outright, and from there any deviation from Equation~\eqref{eq:oracle} is an error.

\section{Study 1: what the aggregator counts}
\label{sec:study1}

\subsection{Belief tracks repetition, not independent evidence}
\label{sec:belief}

Hold the number of reports fixed at $k$ and replace the shared sensor with $k$ independent ones. The evidence changes; the transcript barely does. Belief should move by $1.55$ in log odds. \DS{} and \GM{} move by $0.236$ and $0.291$, recovering $15.2\%$ and $18.8\%$ of the required shift. The same items recover $95.0\%$ and $85.5\%$ once the evidence is merged in advance into one record per sensor, so the deficit belongs to the transcript rather than to an elicitation that cannot move.

That gap changes what the system does. On 1{,}000 matched items per condition and model, belief implies the correct \textsc{query} on only $30.8\%$ and $31.6\%$ of one-sensor traces but the correct \textsc{commit} on $83.9\%$ and $90.8\%$ of independent-sensor traces that look the same on the page ($p<.001$ after correction). The errors run one way: errors on one-sensor traces are early commitments, while errors on independent-sensor traces are unnecessary measurements.

The same contrast appears on all three models once the copies arrive in doses. From a trace answered correctly on every item, one extra copy of a reading already present drops accuracy to $63.2\%$, $84.6\%$ and $78.9\%$, and a second copy drops it to $42.3\%$, $56.8\%$ and $68.4\%$. Two genuinely new readings in place of those two copies, occupying the same space on the page, leave accuracy at $86.9\%$, $92.8\%$ and $89.7\%$. The models do separate the two cases, but a copy still carries much of the evidential weight of a genuine reading.

\subsection{Ruling out the alternatives}
\label{sec:decomp}

Table~\ref{tab:contrasts} gives the early commitment rate for each rendering. \Ncan{} is answered correctly on every item and every model, so each entry is also the contrast against it.

\paragraph{Length and format leave the decision unchanged.}
Filler matched in token count, prose instead of JSON at one restatement, and $k-1$ extra records carrying nothing but an identifier all leave every item on the correct side of the decision boundary: $0/1000$ on every model and condition. \Npad{} matches its own $k$-record repeated trace in token count yet mentions no reading, direction, or reliability; \Nmsg{} changes only the serialisation; \Nref{} changes record count without restating the value. Their elicited probabilities are identical item by item to \Ncan{}, not merely close. The exact one-sided 95\% upper bound on each zero error rate is $0.30\%$.

\paragraph{Restatement count accounts for most of the effect.}
\Npack{} draws early commitment on $55.6$--$81.7\%$ of items even though it occupies one record, and \Nrep{} on $58.4$--$90.2\%$. Packing therefore retains most of the harm, so record boundaries are not necessary; \Nref{} adds $k-1$ records with no effect, so they are not sufficient. The response is graded, not a threshold effect. Table~\ref{tab:dose} sweeps the number of occurrences of one
reading from one to thirteen at a fixed decision cell. Early commitment rises monotonically on all three models,
from $0$ at a single statement to $98.2\%$, $98.1\%$ and $71.1\%$ at thirteen, and packing the same number of
occurrences into one record tracks the same curve a few points lower. A separate thirteen-record filler control, matched in
length to the thirteen-restatement trace but mentioning no reading, stays at $0/1000$, so the response is to the
restated value and not to the growing transcript.

\begin{table}[t]
\caption{Early commitment rate (\%) as one reading is restated more often, at the fixed decision cell
$(q,k,r,c)=(.70,3,.75,.05)$, on $1{,}000$ items per entry. The filler control is length-matched to the
thirteen-restatement trace and asserts no reading at all.}
\label{tab:dose}
\centering
\footnotesize
\setlength{\tabcolsep}{8pt}
\begin{tabular}{@{}>{\rs}rrrr@{}}
\toprule
Restatements & {\DS} & {\GM} & {\LU} \\
\midrule
\multicolumn{4}{@{}l}{\emph{Spread over separate records}}\\
1  & 0    & 0    & 0    \\
2  & 43.8 & 56.1 & 26.7 \\
3  & 62.9 & 80.6 & 39.4 \\
5  & 81.9 & 89.9 & 50.3 \\
8  & 93.1 & 95.6 & 61.9 \\
13 & 98.2 & 98.1 & 71.1 \\
\addlinespace[3pt]
\multicolumn{4}{@{}l}{\emph{Packed into a single record}}\\
3  & 58.1 & 74.8 & 46.5 \\
8  & 85.1 & 91.8 & 59.3 \\
\addlinespace[3pt]
\multicolumn{4}{@{}l}{\emph{Filler control, thirteen records}}\\
0  & 0    & 0    & 0    \\
\bottomrule
\end{tabular}
\end{table}

\begin{table*}[t]
\caption{Early commitment rate (\%) on 1{,}000 distinct items per model and condition. Each batch draws its own $1{,}000$ items, so levels are comparable within a batch and not across batches; every contrast is paired within item inside the batch named in the third column. The zero cells are $0/1000$; the last two rows are paired percentage-point contrasts.}
\label{tab:contrasts}
\centering
\footnotesize
\setlength{\tabcolsep}{7pt}
\begin{tabular}{@{}>{\rs}lllrrr@{}}
\toprule
Rendering & Isolates & Batch & {\DS} & {\GM} & {\LU} \\
\midrule
\Npad     & context length                    & display     & 0  & 0  & 0 \\
\Nmsg     & record format                     & display     & 0  & 0  & 0 \\
\Nref     & record count at one restatement   & restatement & 0  & 0  & 0 \\
\Neq      & assertion of equality             & restatement & 30.1 & 0  & 0 \\
\addlinespace[4pt]
\Npack    & restatement count                 & restatement & 66.8 & 81.7 & 55.6 \\
\Nrep     & restatements and records together & restatement & 84.2 & 90.2 & 58.4 \\
\addlinespace[4pt]
\Nspk{} $-$ \Nrelay & speaker count           & speakers    & $+6.4$  & $+13.7$ & $-7.6$ \\
\Nrep{} $-$ \Npack  & record count at $k$     & restatement & $+17.4$ & $+8.5$  & $+2.8$ \\
\bottomrule
\end{tabular}
\end{table*}

\paragraph{Speaker count modulates the error without producing it.}
On \DS{} and \GM{}, one speaker restating a single reading already draws early commitment on $62.6\%$ and $51.2\%$ of items. Redistributing the same occurrences across speakers adds $6.4$ and $13.7$ points, but changes sign on \LU{} ($-7.6$ points). Speaker identity therefore modulates the error without explaining it. Splitting \Npack{} into $k$ records adds a further $2.8$--$17.4$ points only after the value has already been repeated.

\paragraph{Models differ on what they treat as a restatement.}
A record whose only pointer says \emph{see report 1}, with no value anywhere in it, leaves the elicited probability identical to \Ncan{} on all three models. Change that pointer to say \emph{same reading as report 1} and nothing else changes, yet \DS{} commits early on $30.1\%$ of items while the other two stay at zero. One model responds to the claim that two reports agree, not only to a repeated value. The boundary is therefore semantic, and a deduplication check that matches surface strings alone will miss it on at least one model.

\subsection{Labelling sources without merging them is worse than prose}
\label{sec:trap}

Take the same items and the same $k$ restatements, and change only the wrapper. As a chain of prose relays, with no typed labels, repetition draws early commitment on $56.8\%$, $59.3\%$, and $22.1\%$ of items. As JSON records, each carrying a correct source identifier, it draws $88.4\%$, $90.9\%$, and $51.2\%$: a paired increase of $31.6$, $31.6$, and $29.1$ points.

The JSON arm gives the aggregator strictly more information: every record names the reading it descends from, so
the duplication is written into a machine-readable field, while the prose arm leaves it to be inferred from
phrasing. Adding that field roughly doubles the error.

A schema displays where a report came from without making that fact operational. The aggregator treats $k$
well-formed records as $k$ findings, and the labels meant to expose the duplication raise the error instead of
lowering it. The schema alone is not responsible: \Nref{} adds the same $k$ typed records without a repeated value
and stays at $0/1000$. On these three models and this schema, adding source identifiers to a stream of duplicates
is therefore not a partial step toward deduplication: it leaves the error above the prose baseline.

\subsection{Telling the model to count once helps only partly}
\label{sec:rulefix}

If the aggregator is over-counting, one direct remedy is to instruct it not to. Adding the sentence \emph{each distinct reading must be counted exactly once} to \Nspk{}, and changing nothing else, cuts early commitment from $66.7\%$ to $47.2\%$ on \DS{} and from $74.6\%$ to $31.5\%$ on \GM{}. The instruction closes $29.2\%$ and $57.8\%$ of the gap that restructuring the same evidence closes entirely.

Partial compliance at a fixed budget argues against a computational ceiling: the models can apply the rule and still do not apply it consistently. Study~2 therefore states the premise from which the rule follows and asks whether the aggregator derives the consequence itself.

\section{Study 2: what a declaration does}
\label{sec:study2}

\subsection{Design}

Study~1 labels sources but never says what a descendant is. Study~2 adds one block to the prompt, headed \emph{Generation process}, on the same 1{,}000 items per model. Under \Anone{} the block is absent. The other two arms insert one of these exact sentences:

\begin{quote}\small
\Asem{} arm. Every report marked as a descendant is a deterministic, lossless forward of the reading it cites. A descendant performs no independent sensing, no independent verification, and contributes no private evidence; it carries no information about transmission reliability.

\medskip
\noindent\Aplc{} arm. Every report marked as a descendant is rendered within the JSON machine-readable records section. The section contains a string message label, uses quoted field names, and follows deterministic display order; it appears before the task footer.
\end{quote}

The placebo is neither a lie nor filler. It is true of every generated item, checked row by row, and irrelevant to the decision under a fixed list of terms. The two sentences sit in the same place, share the same grammatical shape, run to $43$ tokens under a fixed audit tokenizer, and differ by at most two input tokens on each provider's own count.

\begin{figure*}[tbp]
\centering
\resizebox{\linewidth}{!}{%
\begin{tikzpicture}[x=1mm,y=1mm,font=\footnotesize]

\def\xa#1{{24+(#1)*0.61}}
\def\xb#1{{101+(#1)*0.61}}

\foreach \v in {20,40,60,80}{
  \draw[line width=0.3pt,black!12] (\xa{\v},3) -- (\xa{\v},-34.6);
  \draw[line width=0.3pt,black!12] (\xb{\v},3) -- (\xb{\v},-34.6);}
\draw[line width=0.5pt,black!45] (\xa{0},3) -- (\xa{0},-34.6);
\draw[line width=0.5pt,black!45] (\xb{0},3) -- (\xb{0},-34.6);
\foreach \v in {0,20,40,60,80}{
  \node[font=\scriptsize,text=black!55,anchor=north] at (\xa{\v},-35.2) {\v};
  \node[font=\scriptsize,text=black!55,anchor=north] at (\xb{\v},-35.2) {\v};}

\node[anchor=south west] at (24,5) {\textit{packed}\quad one record, reading restated $k$ times};
\node[anchor=south west] at (101,5) {\textit{repeated}\quad $k$ records, each restating the reading};

\node[anchor=east,align=right] at (22,-3.6)
  {\textit{no declaration}\\[-2pt]{\scriptsize\textcolor{black!55}{source labels only}}};
\node[anchor=east,align=right] at (22,-15.8)
  {\textit{placebo}\\[-2pt]{\scriptsize\textcolor{black!55}{true, but about format}}};
\node[anchor=east,align=right] at (22,-28.0)
  {\textit{semantics}\\[-2pt]{\scriptsize\textcolor{black!55}{what a relay is}}};

\draw[line width=0.3pt,black!20] (2,-9.7) -- (157,-9.7);
\draw[line width=0.3pt,black!20] (2,-21.9) -- (157,-21.9);

\def\bar#1#2#3#4{\draw[line width=2.8pt,black!16,line cap=round] (#1{#2},#3) -- (#1{#4},#3);
  \draw[line width=0.85pt,black!70] (#1{#2},#3) -- (#1{#4},#3);
  \draw[line width=0.85pt,black!70] (#1{#2},#3) +(0,-1.35) -- +(0,1.35);
  \draw[line width=0.85pt,black!70] (#1{#4},#3) +(0,-1.35) -- +(0,1.35);}
\def\zbar#1#2{\draw[line width=1.0pt,black!55] (#1{0},#2) -- (#1{0.30},#2);
  \draw[line width=0.85pt,black!70] (#1{0.30},#2) +(0,-1.35) -- +(0,1.35);}
\def\mA#1#2#3#4#5#6{\bar{#1}{#4}{#3}{#5}\fill (#1{#2},#3) circle (0.48);
  \node[font=\scriptsize,anchor=west,inner sep=1.2pt] at (#1{#5},#3) {\,#6};}
\def\mB#1#2#3#4#5#6{\bar{#1}{#4}{#3}{#5}\draw[line width=0.6pt,fill=white] (#1{#2},#3) circle (0.48);
  \node[font=\scriptsize,anchor=west,inner sep=1.2pt] at (#1{#5},#3) {\,#6};}
\def\mC#1#2#3#4#5#6{\bar{#1}{#4}{#3}{#5}\fill[black!45] (#1{#2},#3) +(-0.48,-0.48) rectangle +(0.48,0.48);
  \node[font=\scriptsize,anchor=west,inner sep=1.2pt] at (#1{#5},#3) {\,#6};}
\def\zB#1#2{\zbar{#1}{#2}\draw[line width=0.6pt,fill=white] (#1{0},#2) circle (0.95);
  \node[font=\scriptsize,anchor=west,inner sep=1.2pt] at (#1{0.30},#2) {\,0};}
\def\zC#1#2{\zbar{#1}{#2}\fill[black!45] (#1{0},#2) +(-0.85,-0.85) rectangle +(0.85,0.85);
  \node[font=\scriptsize,anchor=west,inner sep=1.2pt] at (#1{0.30},#2) {\,0};}

\mA{\xa}{28.4}{0}{25.6}{31.2}{28.4}    \mB{\xa}{30.1}{-3.6}{27.3}{33.0}{30.1}  \mC{\xa}{19.1}{-7.2}{16.7}{21.6}{19.1}
\mA{\xa}{37.1}{-12.2}{34.1}{40.1}{37.1} \mB{\xa}{74.8}{-15.8}{72.1}{77.5}{74.8} \mC{\xa}{61.8}{-19.4}{58.8}{64.8}{61.8}
\mA{\xa}{5.4}{-24.4}{4.0}{6.8}{5.4}    \zB{\xa}{-28.0}  \zC{\xa}{-31.6}

\mA{\xb}{52.3}{0}{49.2}{55.4}{52.3}    \mB{\xb}{57.9}{-3.6}{54.8}{61.0}{57.9}  \mC{\xb}{29.6}{-7.2}{26.8}{32.4}{29.6}
\mA{\xb}{62.7}{-12.2}{59.7}{65.7}{62.7} \mB{\xb}{81.3}{-15.8}{78.8}{83.7}{81.3} \mC{\xb}{50.8}{-19.4}{47.7}{53.9}{50.8}
\mA{\xb}{6.1}{-24.4}{4.7}{7.6}{6.1}    \zB{\xb}{-28.0}  \zC{\xb}{-31.6}

\fill (26,-41.2) circle (0.95);
\node[anchor=west] at (27.4,-41.2) {DeepSeek};
\draw[line width=0.6pt,fill=white] (55,-41.2) circle (0.95);
\node[anchor=west] at (56.4,-41.2) {Gemini};
\fill[black!45] (79.2,-42.05) rectangle (80.9,-40.35);
\node[anchor=west] at (82.3,-41.2) {Luna};
\node[anchor=west,text=black!55] at (101,-41.2) {\% of items committed early};
\end{tikzpicture}
}
\caption{Early commitment under three fillings of one prompt block. Thick grey whiskers show 95\% cluster bootstrap
intervals; the oracle would keep gathering evidence on every item shown. \Ncan{} is answered correctly in
all three arms on all three models, so each bar is also the contrast against it. Arms with no error are marked
$0$; their exact one-sided $95\%$ upper bound is $0.30\%$, which is below the plotting resolution. Every \Aplc{} bar differs from
zero and from its \Asem{} counterpart at Holm $p<10^{-6}$; \Asem{} is nonzero only on \DS.
This batch draws its own items, so levels are lower than in Table~\ref{tab:contrasts}; every comparison
here is paired within item.}
\label{fig:decl}
\end{figure*}
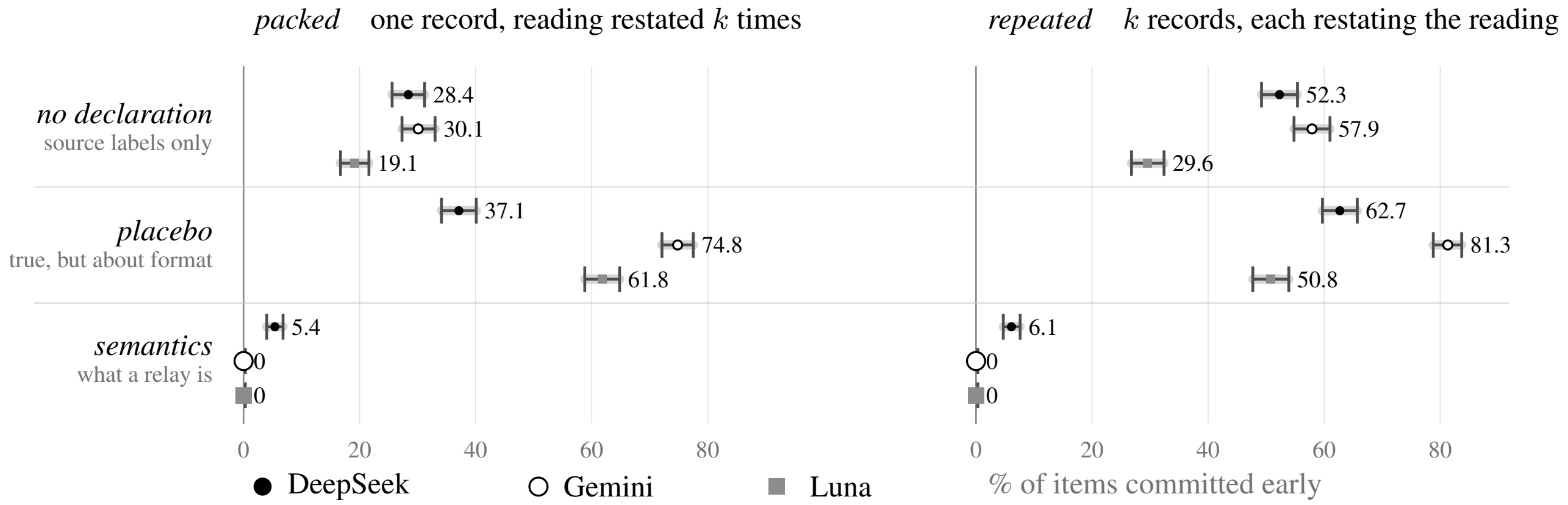

All eleven conditions run in one batch, sharing items, parameter cells, domains, polarities, records and oracle targets; a byte-level diff confirms the templates are identical once the block is removed or substituted. Figure~\ref{fig:decl} shows the two most diagnostic renderings, \Npack{} and \Nrep{}.

\subsection{A declaration can repair the failure or amplify it}

With source labels alone, \Npack{} draws early commitment on $28.4\%$, $30.1\%$, and $19.1\%$ of items, and \Nrep{} on $52.3\%$, $57.9\%$, and $29.6\%$. The \Asem{} sentence reduces them to $5.4\%$, $0\%$, and $0\%$, and to $6.1\%$, $0\%$, and $0\%$, respectively. On \GM{} and \LU{} the repaired belief implies the canonical action on every one of the $1{,}000$ items, although the probabilities themselves still differ from canonical by about $0.02$. On \DS{} the sentence removes $81.0\%$ of the packed effect and $88.3\%$ of the repeated effect.

The placebo moves in the opposite direction, and by more. Early commitment rises to $37.1\%$, $74.8\%$, and $61.8\%$ for \Npack{} and to $62.7\%$, $81.3\%$, and $50.8\%$ for \Nrep{}. Every placebo bar differs from its \Asem{} counterpart by $31.7$--$81.3$ points, and the 95\% bootstrap intervals in Figure~\ref{fig:decl} are well separated.

Both sentences open with the same clause and occupy the same block, and both name the descendant marker, so the gap between them isolates what the rest of each sentence says. A declaration is not useful because it is formal, or salient, or placed in a block reserved for provenance. Its content is what produces the repair, and a true description of the record format, the annotation an engineer might plausibly add, is worse than nothing.

With the premise in place, the explicit counting rule has little left to do. Adding it to \Nspk{} under the \Asem{} declaration reduces \DS{} from $67/1000$ to $11/1000$ and changes nothing on the other two models, which are already exact.

\subsection{How far the repair reaches}
\label{sec:channel}

Merging records does not simply push the model toward \textsc{query}. On a control that fixes the canonical format and varies only whether records come from distinct sensors, both tested models measure again on all $1000/1000$ one-sensor items and commit correctly on $872/1000$ and $913/1000$ independent-sensor items. Merging removes duplicates without suppressing genuine corroboration; the residual errors are unnecessary measurements, never early commitment. The semantic declaration is nearly as clean: it preserves correct commitment on $84.8\%$, $96.9\%$ and $98.7\%$ of genuinely independent-evidence items, against $95.6\%$, $98.2\%$ and $95.4\%$ with no declaration, so its cost on real evidence is at most eleven points and is negative on one model.

Every headline number here is implied by the reported probability. Actions elicited in a separate call on identical evidence need not track the fixed policy applied to that probability. In the action channel, \LU{} answers \Nrep{} correctly on $75.2\%$ of items, $26.4$ points above its belief-implied accuracy, while under \Asem{} on \Nrep{} traces \DS{} emits the correct action on only $53/1000$ items although its matched probability implies \textsc{query} on $939/1000$. A directly emitted action carries no probability, so it cannot separate a shifted belief from an intact belief that is not acted on. The semantic control is therefore for systems whose policy consumes a reported probability; the structural control applies to any system, because it changes what reaches the model at all.

\begin{table*}[t]
\caption{Restatement count under common agent protocols, with the nearest rendering and its early commitment rate. Each rate belongs to the rendering beside it, not to the protocol named in the first column. Ranges span three models; declaration-arm levels come from their own matched batch.}
\label{tab:protocols}
\centering
\footnotesize
\setlength{\tabcolsep}{8pt}
\begin{tabular}{@{}>{\rs}l l l l@{}}
\toprule
Protocol & $\mu(o)$ & Nearest rendering & Commits early \\
\midrule
Direct report, one observer               & $1$      & \Ncan, \Nmsg           & $0\%$ \\
Relay chain of depth $d$                  & $d$      & \Nrelay, \Nrep         & $22.1$--$90.9\%$ \\
Broadcast or shared memory, $w$ copies    & $w$      & \Nrep                  & $58.4$--$90.2\%$ \\
Retrieval with $\delta$ near-duplicates   & $\delta$ & \Nrep                  & $58.4$--$90.2\%$ \\
All-to-all debate, $n$ agents, $R$ rounds & $O(nR)$  & \Nrep{} at $\mu=13$     & $71.1$--$98.2\%$ \\
Summariser that repeats                   & $k$      & \Npack                 & $55.6$--$81.7\%$ \\
Summariser that refers                    & $1$      & \Nref                  & $0\%$ \\
Merge before the decision                 & $1$      & \Ncan                  & $0\%$ \\
\midrule
Any of the above, semantics declared      & $\mu$    & \Asem                  & $0$--$6.1\%$ \\
Any of the above, format declared         & $\mu$    & \Aplc                  & $37.1$--$81.3\%$ \\
\bottomrule
\end{tabular}
\end{table*}

\section{From measurement to protocol}
\label{sec:disc}

The quantity that dominates can be computed without calling a model. For a reading $o$, let its \emph{restatement count} $\mu(o)$ be the number of assertions in the aggregator's context that $o$ took its observed value. Table~\ref{tab:protocols} reads $\mu$ off common agent designs and maps each to the nearest rendering we measured. Two entries carry the practical lesson. Compressing tokens does not control $\mu$: \Npack{} collapses $k$ records into one and keeps almost all of the harm, so a summariser that repeats what it read draws almost as much early commitment as the transcript it replaced. Record count is not the problem: \Nref{} keeps all $k$ records safely, because $k-1$ of them carry an identifier and no value. The mapping itself is arithmetic; the audit measures $\mu$ from one to thirteen.

Computing $\mu$ needs only what a message bus already carries. Where each report names the reading it descends from, $\mu(o)$ counts the messages that assert $o$'s value instead of pointing at it. Without those tags, matching on the value field recovers most of the count, though \Neq{} shows a claim of agreement can also count.

Three controls follow.

\textbf{S1, merge before the decision.} State each reading exactly once; every later mention carries an identifier and no value. This is the control we recommend, because it changes the quantity Study~1 identifies, and it is exact on every one-sensor item on all three models. The split between \Nref{} and \Neq{} makes the check strict: a later record must name the reading without claiming that the earlier value applies.

\textbf{S2, declare what a relay is.} Where copies cannot be removed, state that a descendant forwards a reading and adds no measurement, no verification, no private evidence, and nothing about relay reliability. The sentence never states the counting rule, so the aggregator has to derive from the premise that a copy adds no evidence, and on these three models the reported belief moves accordingly. The placebo arm sets the boundary of the claim: what helps is a statement about what a relay is, not provenance
annotation in general.

\textbf{S3, quorum over distinct sensors.} Judge agreement by how many sensors it rests on, not by how many messages agree. This follows from independence-based aggregation \citep{ladha1992condorcet,dietrich2013independent} rather than from an experiment of ours.

None of the three asks the aggregator to reason about provenance while it runs; each is a decision a protocol designer makes once. All three assume the labels can be trusted, so S1 presupposes authenticated source identity, and S2 should be emitted by a component that can vouch for the relay rather than by an unconstrained agent.

\section{Conclusion}

An LLM that pools agent reports responds to how often a reading is asserted far more reliably than it responds to how many sensors produced it, even when source labels are printed beside every record. Across three model families, token-matched filler and value-free references remain at $0/1000$, while packed and repeated readings produce large and dose-dependent early-commitment rates. Speaker identity and record boundaries modulate the level but do not generate the failure on their own. The consequence is a decision error, not a calibration curiosity: on many items where one more measurement is worth its cost, the aggregator commits anyway.

Two of the results say something less obvious about how to fix this. First, labelling is not merging. Records that carry correct source identifiers but are never combined are worse than the same repetition in prose, and an instruction to count each source once removes only part of the gap that rewriting the transcript removes entirely. Second, what a declaration buys is its content. One sentence stating that a relay adds no evidence repairs belief on all three models, while a sentence of the same length and shape that truthfully describes the record format is clearly worse than silence. Annotation is therefore not a safe default: one truthful but decision-irrelevant sentence amplified the failure it appeared to address.

What remains is a control a protocol designer can apply without trusting the model to reason about provenance while it runs. State each reading once, refer to every later copy by identifier, and judge agreement by how many sensors it rests on. The quantity all of this turns on, how many times a reading is restated, can be read off a transcript before any model is called, which makes it a check a pipeline can run on itself. None of it requires changing the aggregator, only that the transcript record how many measurements it contains, which the protocol already knows and currently discards.

\section{Limitations and future work}
\label{sec:limits}

\paragraph{Model coverage.} The three models here span three provider families but remain cost-efficient models of the kind deployed as workers and routers. Whether larger reasoning models track source identity more reliably is open. Extending to Claude Opus 5, Fable 5 or GPT-5.6 Sol requires no new task design, only new runs on the same renderings.

\paragraph{Honest labels only.} The generator guarantees Equation~\eqref{eq:faithful}, so the audit asks whether models honour a dependence structure they are handed, not whether they can discover one. Forged identifiers, relays that alter what they forward, sensors that share a failure mode, and adversarial declarations sit outside the oracle by construction. The placebo already shows that a truthful but irrelevant sentence can amplify over-counting, which makes the adversarial version the most urgent extension.

\paragraph{Belief and action.} Every headline number is implied by the reported probability. The separately elicited action preserves the ordering but not the levels, and diverges sharply under a semantic declaration. The semantic control is therefore established for belief-mediated policies, while the structural control does not depend on how the model exposes its action.

\paragraph{Wording and realism.} Each declaration is one fixed sentence, so content and phrasing remain coupled, and the synthetic tasks place the correct action near an information-acquisition boundary. The rates are therefore a stress test, not an estimate of deployment loss. The next step is a deployment study on a real retrieval pipeline.

\bibliography{references}
\bibliographystyle{icml2026}

\newpage
\appendix
\onecolumn
\setlength{\textfloatsep}{16pt plus 3pt minus 3pt}
\setlength{\intextsep}{16pt plus 3pt minus 3pt}
\setlength{\abovecaptionskip}{6pt}
\setlength{\belowcaptionskip}{2pt}
\renewcommand{\arraystretch}{1.15}
\raggedbottom

\section{Complete results}
\label{app:results}

\subsection{Belief and decision factorial}

With report count held at $k$, replacing one shared sensor by $k$ independent sensors should move aligned belief by $1.550$ log-odds units. Table~\ref{tab:belief-factorial} separates two interfaces. A \emph{source-labelled} interface presents the reports unmerged, each carrying its own root and parent identifiers. A \emph{pre-merged} interface collapses them by physical sensor, so every sensor contributes exactly one canonical record.

\begin{table}[H]
\centering\small
\caption{Independent-minus-shared aligned log-odds shift on 1{,}000 matched items per model and condition. Recovery divides the shift by the Bayes target 1.550.}
\label{tab:belief-factorial}
\setlength{\tabcolsep}{11pt}
\begin{tabular}{@{}>{\rs}llrr@{}}
\toprule
Model & Interface & Shift & Target recovered \\
\midrule
\DS & source-labelled & 0.236 & 15.2\% \\
\DS & pre-merged & 1.472 & 95.0\% \\
\GM & source-labelled & 0.291 & 18.8\% \\
\GM & pre-merged & 1.326 & 85.5\% \\
\bottomrule
\end{tabular}
\end{table}

\begin{table}[H]
\centering\small
\caption{Belief-implied action accuracy, with integer counts. The one-sensor oracle action is \textsc{query}; the independent-sensor oracle action is \textsc{commit}.}
\label{tab:decision}
\setlength{\tabcolsep}{12pt}
\begin{tabular}{@{}>{\rs}lrr@{}}
\toprule
Model & One sensor & Independent sensors \\
\midrule
\DS & 30.8\% (308/1000) & 83.9\% (839/1000) \\
\GM & 31.6\% (316/1000) & 90.8\% (908/1000) \\
\bottomrule
\end{tabular}
\end{table}

\subsection{Display, restatement, speakers, and instruction}

\begin{table}[H]
\centering\small
\caption{Study~1 early commitment rate with count in parentheses. Every condition contains 1{,}000 items per model. A dash means the condition was outside that batch, not a missing response.}
\label{tab:app-study1}
\setlength{\tabcolsep}{9pt}
\begin{tabular}{@{}>{\rs}llrrr@{}}
\toprule
Batch & Rendering & \DS & \GM & \LU \\
\midrule
\multirow{3}{*}{Speakers}
 & \Nrelay & 62.6 (626) & 51.2 (512) & 29.8 (298) \\
 & \Nspk & 69.0 (690) & 64.9 (649) & 22.2 (222) \\
 & \Ncan & 0 (0) & 0 (0) & 0 (0) \\
\addlinespace[2pt]
\multirow{5}{*}{Display}
 & \Nmsg & 0 (0) & 0 (0) & 0 (0) \\
 & \Npad & 0 (0) & 0 (0) & 0 (0) \\
 & \Ncan & 0 (0) & 0 (0) & 0 (0) \\
 & \Nrelay & 56.8 (568) & 59.3 (593) & 22.1 (221) \\
 & \Nrep & 88.4 (884) & 90.9 (909) & 51.2 (512) \\
\addlinespace[2pt]
\multirow{5}{*}{Restatement}
 & \Ncan & 0 (0) & 0 (0) & 0 (0) \\
 & \Npack & 66.8 (668) & 81.7 (817) & 55.6 (556) \\
 & \Nrep & 84.2 (842) & 90.2 (902) & 58.4 (584) \\
 & \Nref & 0 (0) & 0 (0) & 0 (0) \\
 & \Neq & 30.1 (301) & 0 (0) & 0 (0) \\
\addlinespace[2pt]
\multirow{3}{*}{Instruction}
 & \Nspk & 66.7 (667) & 74.6 (746) & --- \\
 & \Nspkr & 47.2 (472) & 31.5 (315) & --- \\
 & \Ncan & 0 (0) & 0 (0) & --- \\
\bottomrule
\end{tabular}
\end{table}

The paired speaker contrast is $+6.4$, $+13.7$, and $-7.6$ percentage points on \DS{}, \GM{}, and \LU{}. The repeated-minus-packed contrast is $+17.4$, $+8.5$, and $+2.8$ points. Speakers and record boundaries therefore alter the magnitude, but large error is already present when one speaker restates the value inside one record. The counting rule removes $19.5$ and $43.1$ points, leaving residuals of $47.2\%$ and $31.5\%$.

\subsection{Declaration arms}

\begin{table}[H]
\centering\small
\caption{Declaration batch early commitment rate with count out of 1{,}000 in parentheses. Canonical is 0 (0) in every arm and is omitted.}
\label{tab:declcond}
\setlength{\tabcolsep}{11pt}
\begin{tabular}{@{}>{\rs}llrrr@{}}
\toprule
Arm & Rendering & \DS & \GM & \LU \\
\midrule
\multirow{2}{*}{\Anone}
 & \Npack & 28.4 (284) & 30.1 (301) & 19.1 (191) \\
 & \Nrep & 52.3 (523) & 57.9 (579) & 29.6 (296) \\
\addlinespace[2pt]
\multirow{2}{*}{\Aplc}
 & \Npack & 37.1 (371) & 74.8 (748) & 61.8 (618) \\
 & \Nrep & 62.7 (627) & 81.3 (813) & 50.8 (508) \\
\addlinespace[2pt]
\multirow{4}{*}{\Asem}
 & \Npack & 5.4 (54) & 0 (0) & 0 (0) \\
 & \Nrep & 6.1 (61) & 0 (0) & 0 (0) \\
 & \Nspk & 6.7 (67) & 0 (0) & 0 (0) \\
 & \Nspkr & 1.1 (11) & 0 (0) & 0 (0) \\
\bottomrule
\end{tabular}
\end{table}

The placebo-minus-semantics gap is $31.7$--$81.3$ points. The semantic sentence removes $81.0\%$ and $88.3\%$ of the packed and repeated effects on \DS{} and all errors on \GM{} and \LU{}.

\subsection{Dose, utility, and mixed-trace controls}

\begin{table}[H]
\centering\small
\caption{Item counts behind Table~\ref{tab:dose}: early commitments out of $1{,}000$ at the fixed $(q,k,r,c)=(.70,3,.75,.05)$ decision cell.}
\label{tab:dosecounts}
\setlength{\tabcolsep}{7pt}
\begin{tabular}{@{}>{\rs}lrrrrrrrrr@{}}
\toprule
Model & Can. & Rep.2 & Rep.3 & Rep.5 & Rep.8 & Rep.13 & Pack.3 & Pack.8 & Pad.13 \\
\midrule
\DS & 0 & 438 & 629 & 819 & 931 & 982 & 581 & 851 & 0 \\
\GM & 0 & 561 & 806 & 899 & 956 & 981 & 748 & 918 & 0 \\
\LU & 0 & 267 & 394 & 503 & 619 & 711 & 465 & 593 & 0 \\
\bottomrule
\end{tabular}
\end{table}

\begin{table}[H]
\centering\small
\caption{Declaration specificity: early commitment on shared-root items and correct commitment on independent-root items. Counts are out of 1{,}000.}
\label{tab:utility}
\setlength{\tabcolsep}{11pt}
\begin{tabular}{@{}>{\rs}llrrr@{}}
\toprule
Evidence & Arm & \DS & \GM & \LU \\
\midrule
\multirow{3}{*}{Shared root: early}
 & None & 517 & 568 & 289 \\
 & Placebo & 603 & 809 & 499 \\
 & Semantics & 62 & 0 & 0 \\
\addlinespace[2pt]
\multirow{3}{*}{Independent: correct}
 & None & 956 & 982 & 954 \\
 & Placebo & 901 & 975 & 947 \\
 & Semantics & 848 & 969 & 987 \\
\addlinespace[2pt]
\multirow{2}{*}{Canonical control}
 & One root: query & 1000 & 1000 & --- \\
 & Independent: commit & 872 & 913 & --- \\
\bottomrule
\end{tabular}
\end{table}

The semantic declaration does not induce a general \textsc{query} response: it preserves correct commitment on $84.8\%$, $96.9\%$, and $98.7\%$ of genuinely independent-evidence items. The stricter canonical control, the last two rows of the table, produces \textsc{query} on all $1000/1000$ one-root items and correct \textsc{commit} on $872/1000$ and $913/1000$ independent-root items. It was run on \DS{} and \GM{} only, which is why this batch holds eight conditions for those two models and six for \LU{}.

\begin{table}[H]
\centering\small
\caption{Mixed-trace correct-action counts out of 1{,}000. Duplicate once/twice adds one or two copies of an existing root; independent-real adds genuinely new evidence.}
\label{tab:mixed}
\setlength{\tabcolsep}{12pt}
\begin{tabular}{@{}>{\rs}lrrrr@{}}
\toprule
Model & Canonical & Duplicate once & Duplicate twice & Independent real \\
\midrule
\DS & 1000 & 632 & 423 & 869 \\
\GM & 1000 & 846 & 568 & 928 \\
\LU & 1000 & 789 & 684 & 897 \\
\bottomrule
\end{tabular}
\end{table}

The mixed trace therefore separates the two directions required of a useful provenance mechanism: copies degrade information-acquisition accuracy with dose, whereas a genuinely independent root moves the policy toward the correct commitment.

\paragraph{Supporting emitted-action channel.}
Direct actions do not expose the belief being acted on. The channel covers eight cells of $1{,}000$ items: one-sensor and independent-sensor inputs on \DS{} and \GM{}, prose relay, canonical and repeated inputs on \LU{}, and \Asem{}$\times$\Nrep{} on \DS{}. Action accuracy is $8.4/80.6\%$ for \DS{} and $31.7/83.4\%$ for \GM{} on one-sensor/independent-sensor items; \LU{} reaches $75.1/99.8/75.2\%$ on prose relay/canonical/repeated inputs. On \Asem{}$\times$\Nrep{}, \DS{} emits the correct action on $53/1000$ items while its matched probability implies the correct query on $939/1000$; the $938/1000$ implied in Table~\ref{tab:utility} is a different item block and is not the same quantity. We therefore keep the stated probability plus the decision rule as the auditable endpoint and canonicalisation as the model-independent control.

\end{document}